# Large Anomalous Hall Response Driven by Antisite Disorder in FeCoNiCrAl High-Entropy Alloys

Murli Kumar Manglam[1], Arpan Saha[1], Pushpesh Pathak[1], Perumal Alagarsamy[1], Vasudeva Siruguri[2], S. D. Kaushik[3], Binoy K. Hazra[1,*]

[1]Department of Physics, Indian Institute of Technology Guwahati, Assam 781039, India

[2]School of Engineering, Pillai University, Navi Mumbai 410206, India

[3]UGC-DAE Consortium for Scientific Research, Mumbai Centre, 246-C Common Facility Building, BARC Campus, Mumbai - 400085, India

*bkhazra@iitg.ac.in

## Abstract

High-entropy alloys (HEAs) with tunable magnetic properties have emerged as an attractive platform for spintronics owing to their tunable electronic structure and exceptional mechanical stability. Here, we investigate the magneto-transport and anomalous Hall effect (AHE) in an equiatomic FeCoNiCrAl HEA. The structural studies confirm a single-phase body-centered cubic (BCC) structure, while magnetization studies reveal a soft ferromagnet with a Curie temperature of ~350 K. The HEA exhibits metallic transport with pronounced low-temperature minima arising from enhanced electron-electron interaction quantum corrections, indicating the presence of antisite disorder. Further, the HEA shows a large negative magnetoresistance of 7% at 5 K originating from the suppression of spin-disorder scattering. The anomalous Hall conductivity and anomalous Hall angle are 920 S $cm^{-1}$ and 2.6%, respectively, at 5 K, indicating a giant Hall response in HEAs. A detailed anomalous Hall scaling indicates that extrinsic skew scattering, driven by antisite disorder, is the dominant mechanism governing the large AHE. The antisite disorder is further probed by the neutron diffraction measurements, which reveal a partially B2-ordered structure alongside a BCC phase, resulting in skew scattering. The coexistence of room-temperature ferromagnetism, metallic longitudinal resistivity, and a large AHE establishes FeCoNiCrAl as a promising magnetic HEA for spintronic devices.

# 1. Introduction

High-entropy alloys (HEAs) are multicomponent alloys that contain five or more principal elements in equal or nearly equal proportions [1]. This compositional complexity results in a wide variety of structural, mechanical, magnetic, and electronic properties, making HEAs an emerging class of advanced multifunctional materials. The presence of different principal elements produces high configurational entropy, which lowers the Gibbs free energy. As a result, the simple solid-solution phases are stabilized, suppressing the formation of intermetallic compounds. This entropy-driven stabilization is a key feature underlying the exceptional properties of HEAs. Since their introduction in 2004, HEAs have gained focused interest for their exceptional properties, such as high strength, good ductility, excellent wear resistance, and impressive thermal stability [2]. These characteristics make HEAs particularly promising for a variety of applications, including aerospace and high-temperature components, surface and wear-resistant coatings, energy storage and conversion, electrocatalysis, and biomedical applications [3]. In addition, magnetic HEAs, such as FeCoNiPd and FeCoNiPt, have gained attention for their soft ferromagnetic properties, which coexist with high hardness and also high strength [4]. These characteristics make them an emerging alternative to conventional soft magnetic materials, which typically have poor mechanical strength [5, 6]. Recent observations of the anomalous Hall effect (AHE) in materials, such as CoCrFeNiGa and $Al_{0.7}NiCoFe_{1.5}Cr_{1.5}$, as well as the spin Hall effect in heavy-element-based HEAs like IrCoNiRuAlGa and AlCrMoW, open up opportunities for various spintronic applications [7-11]. However, there exists only limited studies on the magneto-transport properties of magnetic HEAs [7,8, 12-14].

The AHE remains at the center of condensed matter physics research because of its rich fundamental aspects and applications ranging from magnetic sensing to data storage devices. The mechanisms of AHE include extrinsic mechanisms, such as skew scattering and side jump, and intrinsic mechanisms, like the Karplus-Luttinger theory and Berry-phase curvature [7]. Driven by the fundamental physics behind these mechanisms and their technological significance, extensive research on AHE has been conducted on various magnetic materials, including intermetallic alloys, metal oxides, topological materials, and 2D materials [15-25]. However, investigations of AHE and magneto-transport behavior in HEAs remain limited, and the dominant mechanisms governing charge transport in these complex systems are still not well established [7, 8, 26-31]. Among the various magnetic HEA families, 3*d* transition-metal-based Fe-Co-Ni alloys contain high concentrations of Fe, Co, and Ni and exhibit ferromagnetism. However, the addition of alloying elements to Fe-Co-Ni alloys can significantly alter the magnetic response. For instance, Cr is known to substantially reduce magnetization, a phenomenon commonly attributed to the antiparallel alignment of its magnetic moments relative to those of Fe, Co, and Ni [31, 32]. Accordingly, the Curie temperature ($T_C$) has been found to be ~ 200 K for face-centered cubic (FCC) FeCoNiCr alloys. Recent studies have revealed that incorporating Al into equiatomic FeCoNiCr alloys results in a BCC structure and shifts the $T_C$ to a high value above 300 K. The increase in $T_C$ arises from the structural transformation from FCC to BCC induced by Al doping [26]. Furthermore, a ferromagnetic ground state with a Curie temperature below 200 K has been found for the various compositions of $Al_xCoCrFeNi$ (x = 0-2). Notably, this alloy series demonstrates complex structural evolution and tunable magnetic properties with Al inclusion, thereby making these alloys promising candidates for multifunctional magnetic applications [26]. Therefore, the high $T_C$, soft ferromagnetic properties, and exceptional mechanical stability of the equiatomic FeCoNiCrAl HEA system have prompted extensive research into its magneto-transport properties, which remain largely unexplored.

In this study, we have synthesized FeCoNiCrAl HEA using the arc-melting technique. X-ray diffraction confirms the formation of a single-phase BCC structure, and magnetization studies reveal a soft ferromagnetic nature with a $T_C$ of ~350 K. It exhibits metallic transport behavior in its electrical resistivity, with a minimum observed at 60 K. This minimum arises from the competition between enhanced electron-electron interaction quantum correction and contributions from electron-magnon and electron-phonon interactions. Additionally, we observe a large and negative magnetoresistance. The anomalous Hall conductivity is notably large compared to existing reported HEAs at both 5 K and 300 K. A detailed analysis of the scaling between anomalous Hall conductivity and longitudinal conductivity indicates that skew scattering dominates; however, the longitudinal conductivity falls within the intrinsic region rather than the extrinsic region of the conventional anomalous Hall conductivity versus longitudinal conductivity graph. The field-insensitive resistivity minima and the dominant skew-scattering mechanism indicate the presence of antisite disorder, as evidenced by neutron diffraction results. These results provide a detailed understanding of the effect of antisite disorder on spin-dependent charge transport in HEAs and have potential for spintronic applications.

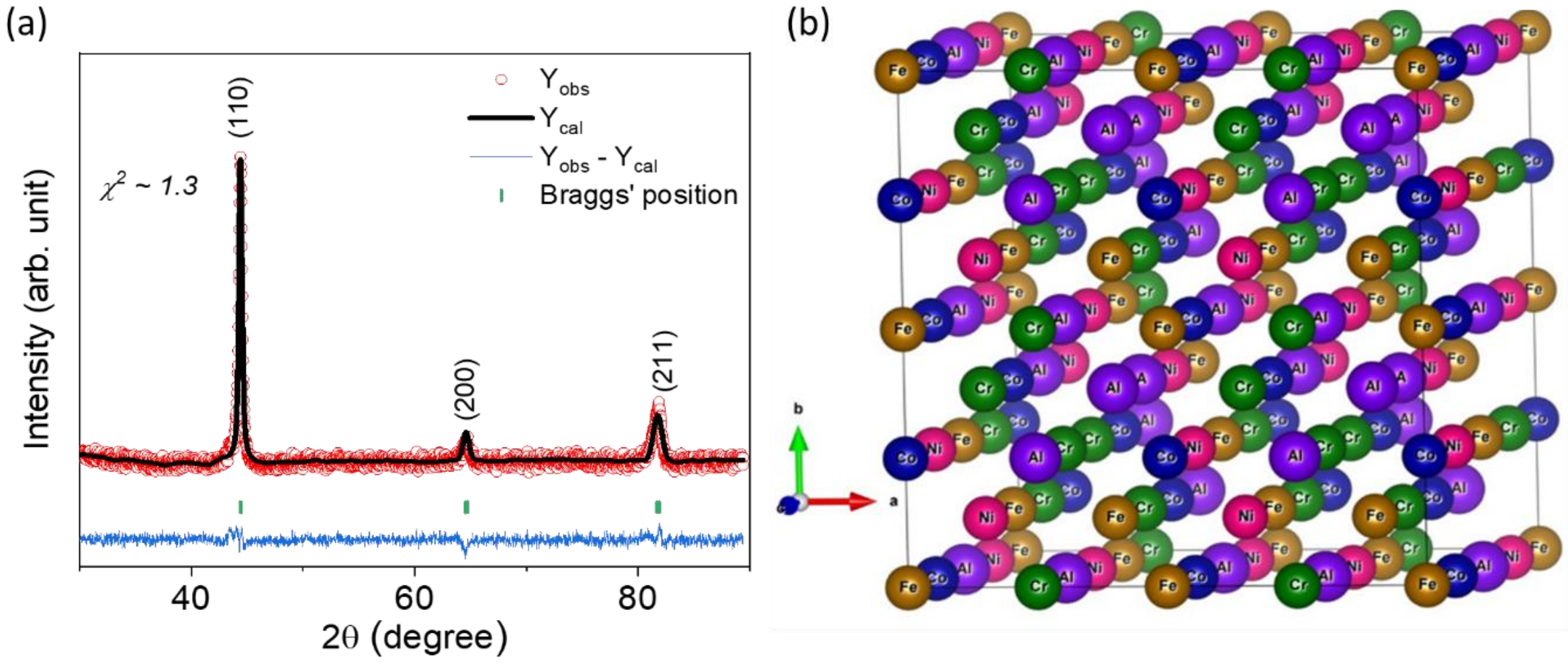

FIGURE 1. (a) Rietveld refinement of the XRD pattern for the annealed FeCoNiCrAl HEA. The observed data, the calculated profile, and their difference are represented by red circles, the black solid line, and the blue line, respectively. The Bragg positions are marked by vertical green ticks. (b) Schematic representation of the BCC FeCoNiCrAl HEA. A 128-atom BCC supercell has been constructed by randomly distributing Fe (golden yellow), Co (blue), Ni (pink), Cr (green), and Al (purple) atoms over the lattice sites to mimic the chemically disordered solid-solution nature of the alloy.

## 2. Results and Discussion

### 2.1 Structural analysis using X-ray diffraction

Equiatomic HEA ingots with a nominal composition of FeCoNiCrAl were synthesized by vacuum arc melting under a high-purity argon atmosphere. The as-cast sample (before annealing) is hereafter referred to as as-prepared FeCoNiCrAl, whereas the sample annealed at 900 °C is referred to as annealed FeCoNiCrAl throughout this study (see experimental section for details). The powder X-ray diffraction (XRD) pattern of the as-prepared FeCoNiCrAl sample shows the dominance of FCC and BCC phases along with a minor secondary phase (See Figure S1a). The minor phase has appeared due to compositional segregation or elemental inhomogeneity during rapid cooling. On the other hand, after annealing at 900 °C, the XRD pattern changes significantly. The presence of (110), (200), and (211) diffraction peaks demonstrates that annealing at high temperature promotes phase transformation toward a stable BCC phase. The XRD intensity increases due to improved crystallinity, enhanced chemical homogeneity, and reduced lattice defects. The Rietveld refinement further confirms the formation of a single-phase BCC structure with the space group $Im\bar{3}m$, having a lattice parameter ($a = b = c$) of 2.876(8) Å, as shown in Figure 1a. The Rietveld refinement yielded a goodness-of-fit ($\chi^2$) value of 1.3, confirming a reliable agreement between the calculated profile and the experimental XRD pattern. Figure 1b presents the extended unit cell of the equiatomic BCC crystal structure of FeCoNiCrAl, obtained from Rietveld refinement, displaying the complex atomic arrangement of different elements. As shown in Figure S1b, the elemental distribution analysis by EDS spectroscopy confirms the presence of all constituent elements, and the atomic percentage matches closely to the nominal equiatomic composition, indicating a chemically homogeneous HEA alloy. The EDS mapping further substantiates the chemical homogeneity of the individual elements as well (see Figure S1c-g).

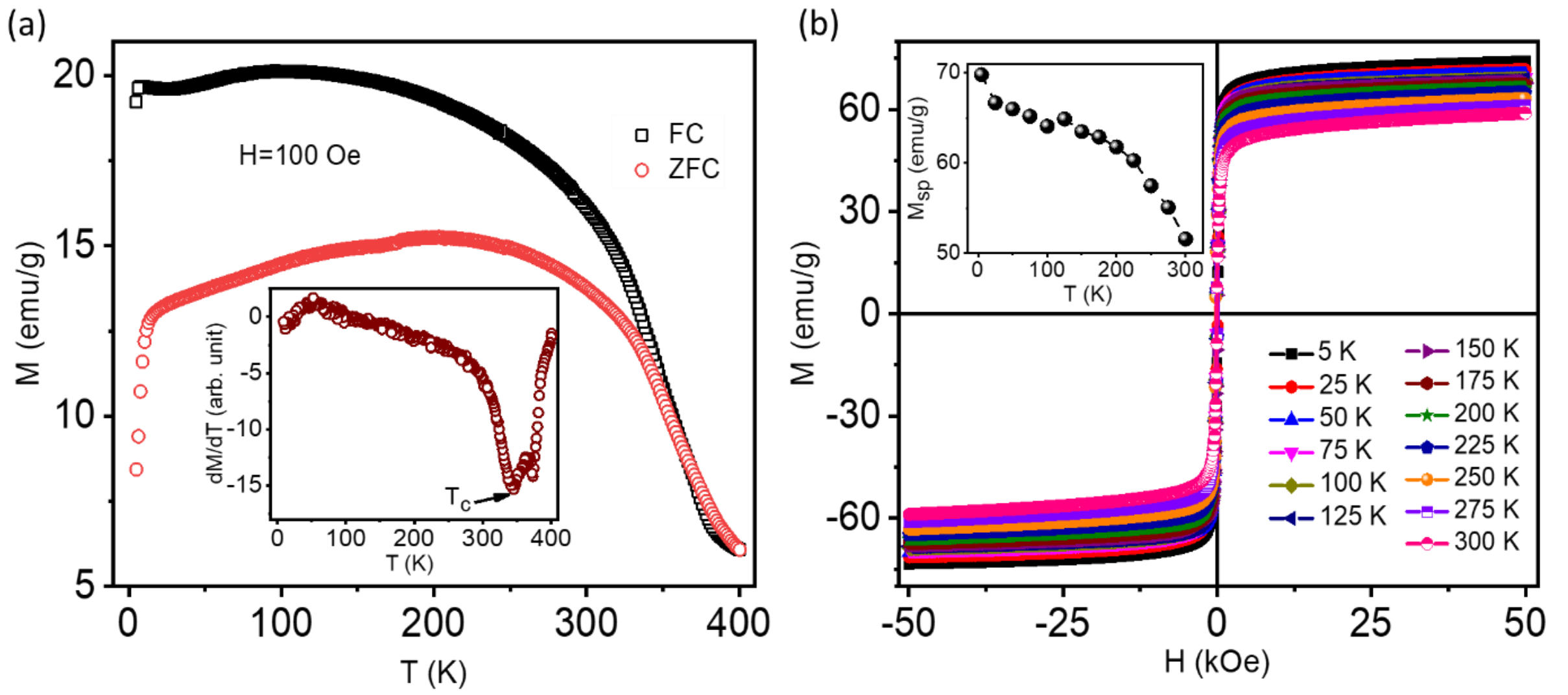

FIGURE 2: (a) Temperature-dependent magnetization curves measured under ZFC and FC conditions for the annealed FeCoNiCrAl HEAs in an applied magnetic field of 100 Oe and in the temperature range 5-300 K. (b) Magnetization as a function of applied magnetic field recorded at temperatures between 5 and 300 K. The inset displays the variation of spontaneous magnetization ($M_{sp}$) with temperature, derived from the extrapolation of the saturation region.

## 2.2 Magnetic ground state and ordering temperature

The transformation from multiphase to single-phase affects the magnetic order and properties of FeCoNiCrAl alloys. Figure S2a illustrates the thermomagnetization data obtained under zero-field-cooled (ZFC) and field-cooled (FC) conditions with a 100 Oe applied magnetic field for the as-prepared FeCoNiCrAl HEA. The minimum observed in the derivative curve (*dM/dT* vs *T*) at T ~ 230 K indicates a magnetic ordering temperature ($T_C$) at which long-range ferromagnetic order starts weakening. The ZFC-FC measurement of annealed FeCoNiCrAl, shown in Figure 2a, demonstrates the magnetic ordering temperature of ~350 K. This significant change in the ordering temperature in the annealed FeCoNiCrAl sample is related to a structural transformation from FCC to BCC phase. The magnetic hysteresis (*M-H*) loops, measured at different temperatures for the as-prepared and annealed FeCoNiCrAl alloys, are shown in Figure S2b and Figure 2b, respectively. The hysteresis loops saturate at low fields, and the coercivity is ~ 46 Oe at 5 K for the annealed sample, indicating soft-ferromagnetic behavior. The spontaneous magnetization ($M_{sp}$) is extracted by extrapolating the high-field data to $H = 0$. The $M_{sp}$ of the annealed and as-prepared samples are 73 and 36 emu/g at $T = 5$ K, respectively, and decreases monotonically with increasing temperature for both samples, a typical behavior of ferromagnetic materials. The decrease originates from thermally excited spin waves and spin-disorder, which progressively reduce long-range magnetic order. The enhancement in $M_{sp}$ in annealed FeCoNiCrAl is attributed to reduced structural disorder, strain relaxation, improved chemical homogeneity, and strengthened exchange interactions. The BCC-structure-based HEAs exhibit strong exchange coupling, which is responsible for the enhancement in spontaneous magnetization and ordering temperature of the annealed HEA sample [26]. These results, together with the ZFC-FC measurements, demonstrate that annealing promotes long-range ferromagnetic ordering in the annealed FeCoNiCrAl HEA alloy.

## 2.3 Longitudinal resistivity and magnetoresistance

Figures S3a and 3a display the temperature-dependent longitudinal resistivity, $\rho_{xx}$ (T), measured at 0 and 90 kOe over the temperature range of 5 K to 300 K for the as-prepared and annealed FeCoNiCrAl HEAs, respectively. The residual longitudinal resistivity ($\rho_0$) is found to be ~ 180 μΩ-cm for the as-prepared sample at $H$=0 Oe and $H$=90 kOe. In contrast, $\rho_0$ decreases significantly for the annealed FeCoNiCrAl sample and becomes 29.3 and 27.4 μΩ-cm at $H$=0 Oe and $H$=90 kOe, respectively. A similar resistivity value has been reported for other high-entropy alloys [4, 8]. The residual resistivity ratio (RRR), defined as $\rho_{xx}$ (300 K)/ $\rho_{xx}$ (5 K), of the annealed sample has been determined to be 1.08. Such a low RRR value indicates significant grain boundary or disorder scattering [4, 8, 16]. For the annealed FeCoNiCrAl HEA, $\rho_{xx}(T, H = 0)$ and $\rho_{xx}\ (T, H = 90\ kOe)$, exhibit metallic behavior above 60 K, with resistivity increasing monotonically with increasing temperature.

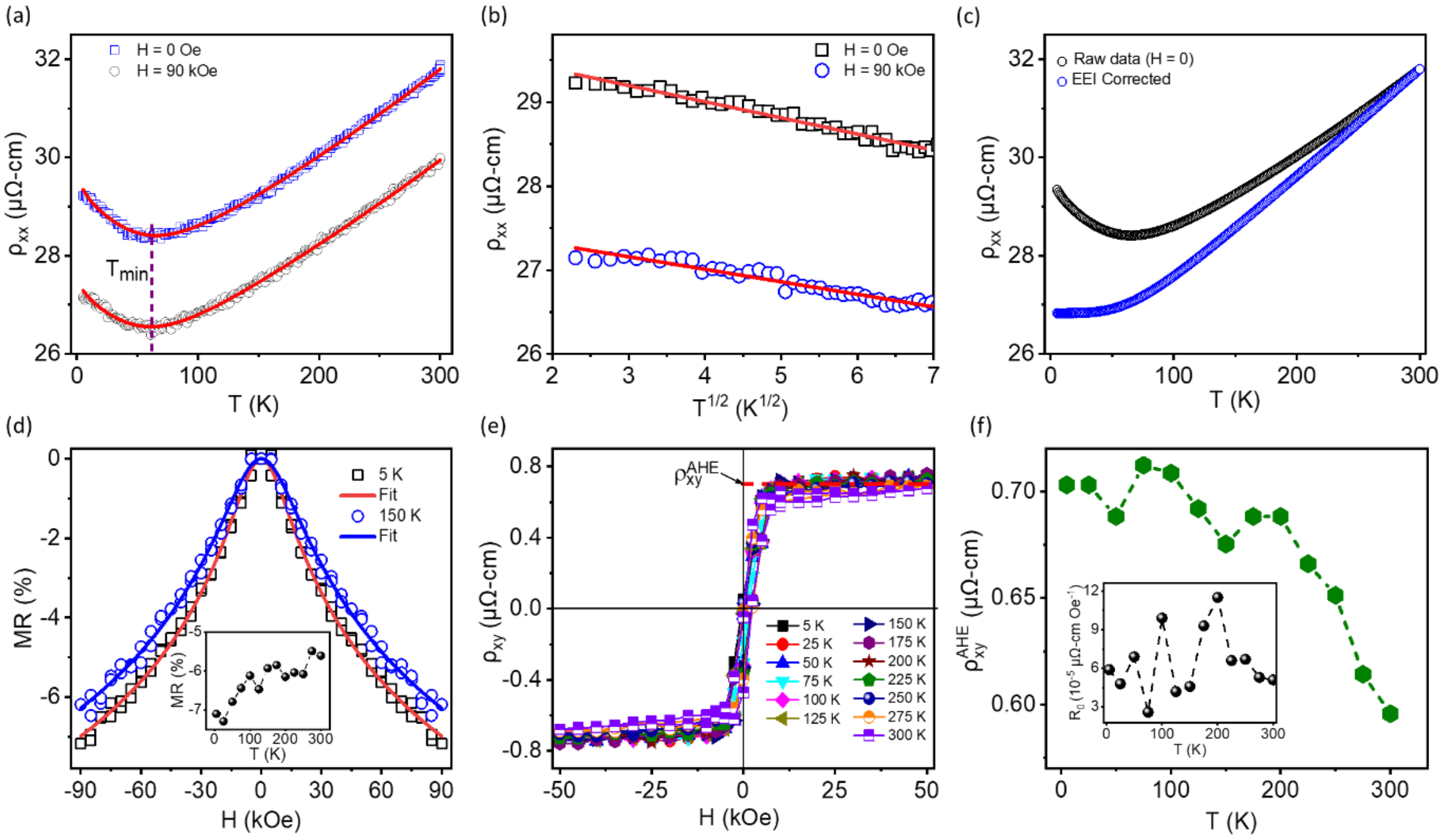

FIGURE 3. (a) Temperature dependence of the $\rho_{xx}$ of the annealed FeCoNiCrAl sample measured at $H$=0 and $H$=90 kOe. The solid lines are the fits based on eq. 1. (b) At low temperature below 60 K, $\rho_{xx}$ varies linearly with $T^{1/2}$ for both $H$=0 and $H$=90 kOe data. (c) Raw and EEI-corrected $\rho_{xx}$ as a function of temperature zero-field resistivity. (d) Magnetoresistance as a function of magnetic field at 5 and 150 K, revealing negative MR. The inset shows the temperature dependence of the MR. (e) Field dependence of the Hall resistivity measured between 5 and 300 K. (f) Temperature evolution of the anomalous Hall resistivity, demonstrating a monotonic decrease with increasing temperature. The inset shows the temperature dependence of the ordinary Hall coefficient.

On the other hand, below 60 K, an upturn in resistivity is observed, indicating the emergence of quantum correction (QC) effects commonly encountered in disordered metallic systems. The low-temperature resistivity minima may originate from enhanced electron-electron interactions (EEI), weak localization (WL), the Kondo effect, and diffuson contribution [16, 33-35]. According to quantum correction transport theory, the resistivity of a disordered conductor can be expressed as the sum of the $\rho_0$ and quantum correction terms ($\rho_{\text{QC}}$), i.e., $\rho_{xx}(\text{T}) = \rho_0 + \rho_{\text{QC}}(\text{T})$. In three-dimensional systems, the EEI contribution typically varies as $-T^{1/2}$ whereas the WL correction follows a $-T^{3/2}$ dependence. The EEI produces a quantum correction to the classical Drude conductivity in disordered conductors at low temperatures. This correction is isotropic and nearly independent of the applied magnetic field [35]. In contrast, WL develops from the constructive interference of time-reversed electron trajectories that preserve phase coherence. As the quantum interference is highly sensitive to magnetic fields, it suppresses the WL contribution by destroying the phase coherence of the interfering electron paths [35, 36]. On the other hand, both the Kondo effect and diffusion contribution display logarithmic temperature ($\ln T$) dependence, and the former one strongly suppresses the external field, whereas the latter is insensitive to the external magnetic field [35, 36]. In the present case, the resistivity minimum ($T_{\min} \approx 60$ K) remains nearly unchanged even after applying high magnetic field of strength 90 kOe, indicating the presence of EEI quantum correction [16, 35]. Further, a nearly linear dependence of $\rho_{xx}$ on $T^{1/2}$ confirms the presence of EEI in the low-temperature regime (Figure 3b). In addition to the quantum correction, inelastic scattering such as electron-electron ($e - e$), electron-magnon ($e - m$), and electron-phonon ($e - p$) scatterings also contribute to the total resistivity and reduces the electron phase coherence as the temperature increases. As a result, the quantum interference effects responsible for resistivity minima diminish, leading to the recovery of conventional metallic behavior for $T > 60$ K. Together with the EEI quantum correction and inelastic scatterings, such as $e - m$ and $e - p$ contributions, are found to be sufficient to explain the $\rho_{xx}$ ($T$) in the present case. The temperature dependence of $\rho_{xx}$, as shown in Figure 3a, can be described well using the equation below: [16]

$$\rho_{xx}\,(T) = \rho_0 - \gamma T^{\frac{1}{2}} + \beta T^2 + \alpha (\frac{T}{\Theta_D})^5 \int_0^{\frac{\Theta_D}{T}} \frac{x^5}{(e^x - 1)(1 - e^{-x})}\, dx \qquad (1)$$

In eq. (1), $\theta_D$ represents the Debye temperature, while $\alpha$ ($e - p$), $\beta$ ($e - m$), and $\gamma$ (EEI) are the strengths associated with the various scattering contributions. The fitting parameters (at $H = 0$ and 90 kOe) are $\beta$ ($1.08 \times 10^{-11}$ and $0.92 \times 10^{-11}$ $\Omega$-cm $K^{-2}$), $\gamma$ ($2.04 \times 10^{-7}$, and $1.6 \times 10^{-7}$ $\Omega$-cm $K^{1/2}$), $\alpha$ ($2.8 \times 10^{-5}$ and $2.6 \times 10^{-5}$ $\Omega$-cm), and $\theta_D$ (416.1 and 409.8 K), respectively.

The $T^2$-dependent contribution to resistivity can originate from either $e - e$ scattering or $e - m$ scattering. Since $e - e$ scattering is nearly insensitive to an applied magnetic field, whereas $e - m$ scattering is suppressed by the magnetic field, the magnetic-field dependence of the resistivity provides an effective means of distinguishing their respective contributions. Below $T_{\min} \approx 60$ K, $e - p$ scattering is negligible, and the transport behavior is primarily governed by EEI together with $e - m$ scattering. Above $T_{\min}$, $e - p$ scattering becomes increasingly important as described by the Bloch-Grüneisen mechanism, while $e - m$ scattering continues to contribute significantly to the resistivity. After correcting the EEI contribution, the zero-field temperature-dependent resistivity shows metallic behavior in the entire temperature range with residual resistivity of $\rho_{0,\mathrm{EEI}}$ = 27 μΩ-cm as shown in Figure 3c. This corrected residual resistivity is subsequently used to calculate the Hall conductivity, Hall angle, and anomalous Hall conductivity in the later section. A possible origin of the EEI contribution is antisite disorder, which is likely to occur in equiatomic FeCoNiCrAl HEA due to the similar atomic radii of Fe, Co, Ni, and Cr. Such antisite disorder-driven EEI quantum correction has been observed in various intermetallic systems where $T_{\mathrm{min}}$ remains insensitive to the magnetic field and shifts to lower temperature with the reduction in antisite disorder [11, 16, 35, 36]. A similar antisite defect has been observed experimentally using the STEM technique in PtZnFeCoNiCr-based HEAs, where the displacement of the heavy element Pt is clearly evident [37]. However, identifying the disorder among the relatively lighter elements, such as Zn, Fe, Co, Ni, and Cr, remains a challenge. The origin of this antisite disorder in the present study is discussed in a later section.

The suppression of $\rho_{xx}$ upon the external magnetic field results in negative magnetoresistance, which is primarily attributed to the suppression of $e-m$ scattering. The magnetoresistance (MR) has been calculated using the following formula [30]:

$$MR\ (\%) = \frac{\rho_{xx}(H) - \rho_{xx}(0)}{\rho_{xx}(0)} \times 100 \tag{2}$$

where $\rho_{xx}(H)$ and $\rho_{xx}(0)$ represent the longitudinal resistivities measured in the presence of a finite and zero magnetic field, respectively. The MR has been calculated from the $\rho_{xx}(T)$ measured at $H$=0 and $H$=90 kOe, revealing a significant negative MR across the entire temperature range. The MR reaches a maximum of approximately -7.1% at $T$ = 5 K and increases to -5.5% at 300 K. A similar trend of negative MR has been observed for HEAs; however, the MR is found to be very large in the present case compared to the previous reports [30]. Further, the $\rho_{xx}$ has been measured as a function of magnetic field in the field range of ± 90 kOe. The MR has also been calculated and plotted against $H$ as shown in Figure 3d. The magnetic-field dependence of the MR measured at 5 and 150 K has been fitted using the semi-empirical Khosla-Fischer (KF) model [37]

$$MR = -A\ln(1 + BH^2) \tag{3}$$

where $A$ characterizes the strength of spin-dependent scattering, while $B$ describes the field-induced suppression of this scattering through exchange interactions between conduction electrons and localized magnetic moments [37-39]. The coefficient $A \propto \sigma_J^2/\sigma_0^2$, where $\sigma_J$ is the exchange scattering cross section, and $\sigma_0$ accounts for all nonmagnetic scattering processes. Therefore, $A$ reflects the magnitude of spin-dependent scattering responsible for the observed negative MR [40, 41]. The KF model, originally developed within Toyozawa's localized magnetic moment framework, has been successfully employed to describe negative MR. The strong agreement between experimental data and the KF model over the entire field range indicates that the negative MR is predominantly governed by spin-dependent scattering in FeCoNiAlCr. In zero field, the random orientation of magnetic moments gives rise to strong spin-disorder scattering of conduction electrons. After application of a magnetic field, these moments progressively align with the field direction, thereby suppressing spin-flip scattering and reducing the electrical resistivity. The slightly larger MR observed at 5 K reflects stronger magnetic disorder and enhanced spin-dependent scattering at low temperatures. With increasing temperature, thermal fluctuations partially weaken the magnetic alignment, resulting in a moderate reduction of the MR magnitude.

## 2.4 Anomalous Hall conductivity

To explore how the antisite disorder affects Hall transport in the FeNiCoCrAl HEA, the transverse resistivity ($\rho_{xy}$) has been measured as a function of applied out-of-plane magnetic field at different temperatures in the range of 5-300 K. The $\rho_{xy}$ initially increases linearly and then saturates at an external magnetic field of strength 10 kOe, which is a typical signature of AHE behavior, as displayed in Figure 3e for the annealed sample. The as-prepared sample also displays AHE, however, the magnitude of anomalous Hall resistivity (AHR) is small due to low spontaneous magnetization (Figure S3b). The AHR is large for the annealed FeCoNiCrAl HEA with low coercivity in the entire temperature range of 5-300 K (Figure 3e). The total Hall resistivity can be expressed as $\rho_{xy}(H) = \rho_{xy}^{OHE} + \rho_{xy}^{AHE}$, where $\rho_{xy}^{OHE} = R_0 H$ and $\rho_{xy}^{AHE} = 4\pi M_{sp} R_{AHE}$ where $R_0$ is the ordinary Hall coefficient, and $R_{AHE}$ is the anomalous Hall coefficient [42, 43]. The anomalous Hall resistivity ($\rho_{xy}^{AHE}$) is obtained by extrapolating the high-field saturated $\rho_{xy}$ to $H$=0 Oe. The $\rho_{xy}^{AHE}$ is extracted for each temperature for the annealed sample which is found to be 0.72 μΩ-cm at 5 K and decreases to 0.58 μΩ-cm at 300 K (Figure 3f).

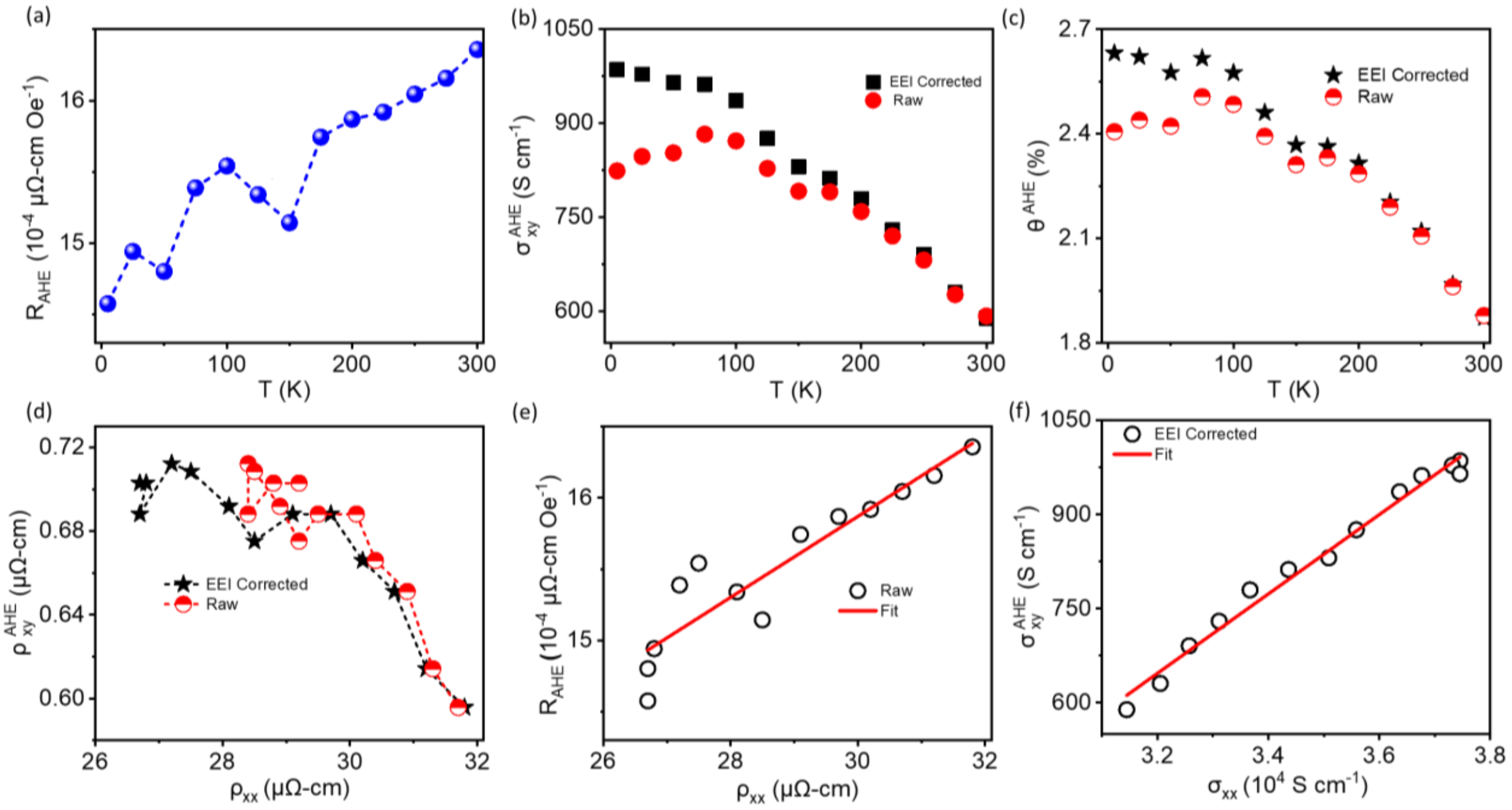

FIGURE 4: (a) Variation of the anomalous Hall coefficient with temperature. (b) Temperature dependence of the $\sigma_{xy}^{\mathrm{AHE}}$ where raw and EEI $\rho_{xx}$ data are used to calculate the conductivity. (c) Anomalous Hall angle as a function of temperature calculated from the raw and EEI-corrected $\rho_{xx}$ . (d) Anomalous Hall resistivity as a function of longitudinal resistivity for raw and EEI $\rho_{xx}$ data. (e) Variation of the $R_{\mathrm{AHE}}$ with $\rho_{xx}$ for EEI $\rho_{xx}$. (f) Variation of the EEI-corrected $\sigma_{xy}^{\mathrm{AHE}}$ with EEI-corrected longitudinal conductivity for the annealed FeCoNiCrAl sample.

The decreasing behavior of $\rho_{xy}^{AHE}$ with temperature is opposite to the conventional temperature dependence of $\rho_{xy}^{AHE}$ which increases as temperature increases [42]. The change in $\rho_{xy}^{AHE}$ is small in the entire temperature range of 5-300 K, which matches well with the magnetization data. The $R_0$ has been calculated for all the temperatures (see inset of Figure 3e), and a positive slope of $R_0$ indicates that holes are the majority charge carriers in the present system [8]. Further, the $R_{\mathrm{AHE}}$ is also evaluated using, $\rho_{xy}^{AHE} = 4\pi M_{\mathrm{sp}} \, R_{\mathrm{AHE}}$, which increases with an increase in temperature (Figure 4a). Note that $M_{\mathrm{sp}}$ which is used here to calculate $\mathrm{R_{AHE}}$, has been evaluated from M-H loops as discussed previously. As the $M_{\mathrm{sp}}$ decreases more rapidly with temperature than the $\rho_{xy}^{\mathrm{AHE}}$, the ratio $\frac{\rho_{xy}^{\mathrm{AHE}}}{M_{\mathrm{sp}}}$ increases, leading to an enhancement of $\mathrm{R_{AHE}}$. As expected, $\mathrm{R_{AHE}}$ is found to be large compared to the $R_0$. To elucidate further understanding of AHE, the anomalous Hall conductivity (AHC) has been determined using the following relation [8].

$$\sigma_{xy}^{AHE} = \frac{\rho_{xy}^{\mathrm{AHE}}}{(\rho_{xx})^2 + (\rho_{xy}^{\mathrm{AHE}})^2} \tag{4}$$

The AHC of the annealed FeCoNiCrAl HEA is found to be 820 S $cm^{-1}$ at 5 K in the presence of finite EEI contribution and increases to 972 S $cm^{-1}$ after correcting EEI contribution, highlighting the significant influence of quantum correction. The AHC decreases progressively with increasing temperature (see Figure 4b), but the AHC obtained in the present sample is significantly higher than that of other reported HEAs in the temperature range of 5 K to 300 K [6, 10]. Further, the anomalous Hall angle (AHA) is another important parameter besides the AHC. It is defined as $\theta^{AHE} = \frac{\sigma_{xy}^{AHE}}{\sigma_{xx}}$, representing the ratio of the transverse anomalous Hall current to the longitudinal charge current. A larger AHA indicates more efficient transverse charge-current generation (or spin-to-charge conversion), making it a key figure of merit for assessing the potential of HEA in spintronic applications. Figure 4c shows the temperature dependence of the AHA for both with and without EEI-corrected data. The AHA reaches a maximum value of 2.4% with EEI and 2.6% after the EEI correction at 5 K, demonstrating an enhancement in the Hall angle upon EEI correction. The AHA decreases progressively with increasing temperature, reaching approximately 1.8% at 300 K. Among the limited number of HEAs investigated to date, the annealed FeCoNiCrAl HEAs exhibit a rare combination of high AHC and a large AHA. The simultaneous enhancement of AHC and AHA in the present alloy indicates that the FeCoNiCrAl HEA is promising for spin transport.

To correlate the origin of the large AHC in the presently investigated sample, the scaling behavior has been analyzed. Often, AHE mechanisms can be distinguished by the dependence of $\rho_{xy}^{\mathrm{AHE}}$ on the $\rho_{xx}$; the skew-scattering contribution is proportional to $\rho_{xx}$, while the side-jump and intrinsic contributions scale as $\rho_{\mathrm{xx}}^2$ [8]. Figure 4d shows the dependence of the $\rho_{xy}^{\mathrm{AHE}}$ on the $\rho_{xx}$ with and without EEI quantum correction. However, a clear linear or quadratic dependence has not been observed from the $\rho_{xy}^{\mathrm{AHE}}$ vs $\rho_{xx}$ scaling [16, 44]. In the next step, $R_{\mathrm{AH}E}$ has been plotted against $\rho_{xx}$ after EEI correction, which shows an almost linear relationship with significant scattering at low temperature (Figure 4e). Nevertheless, the linear relationship demonstrates that the possible scattering mechanism is skew scattering. Further, EEI-corrected $\sigma_{xy}^{AHE}$ has been plotted against EEI-corrected$\sigma_{xx}$, which demonstrates a clear linear relationship indicating that the AHE is predominantly governed by the skew-scattering mechanism (Figure 4f). The skew scattering is likely to originate from the antisite disorder in the present case, as evident from the resistivity minima. The $\sigma_{xx}$ of the annealed sample is ~ $3 \times 10^4$ S $cm^{-1}$ and ~

$5 \times 10^4$ S $cm^{-1}$ at 5 K and 300 K, respectively. Often, three regions are distinguished in the literature based on $\sigma_{xy}^{AHE}$ versus $\sigma_{xx}$ plot using different classes of magnetic materials. Figure 5 summarizes the AHC data into three conventional regions based on the available data on ferromagnetic HEAs, along with a few selective large AHC values. Although the value $\sigma_{xx}$ ($3 \times 10^4$ S/cm) and $\sigma_{xy}^{AHE}$ (~1000 S/cm) suggest that the intrinsic scattering mechanism should dominate in the present sample [8, 45], but skew scattering dominates, driven by the antisite disorder in FeCoNiCrAl HEAs. These results also break the conventional scaling of AHE in the intrinsic region, which needs to be explored theoretically in the future. A similar result has been observed in a chiral magnet MnGe thin film, where a new type of skew scattering mechanism has been proposed as the origin of giant AHC and AHA [46].

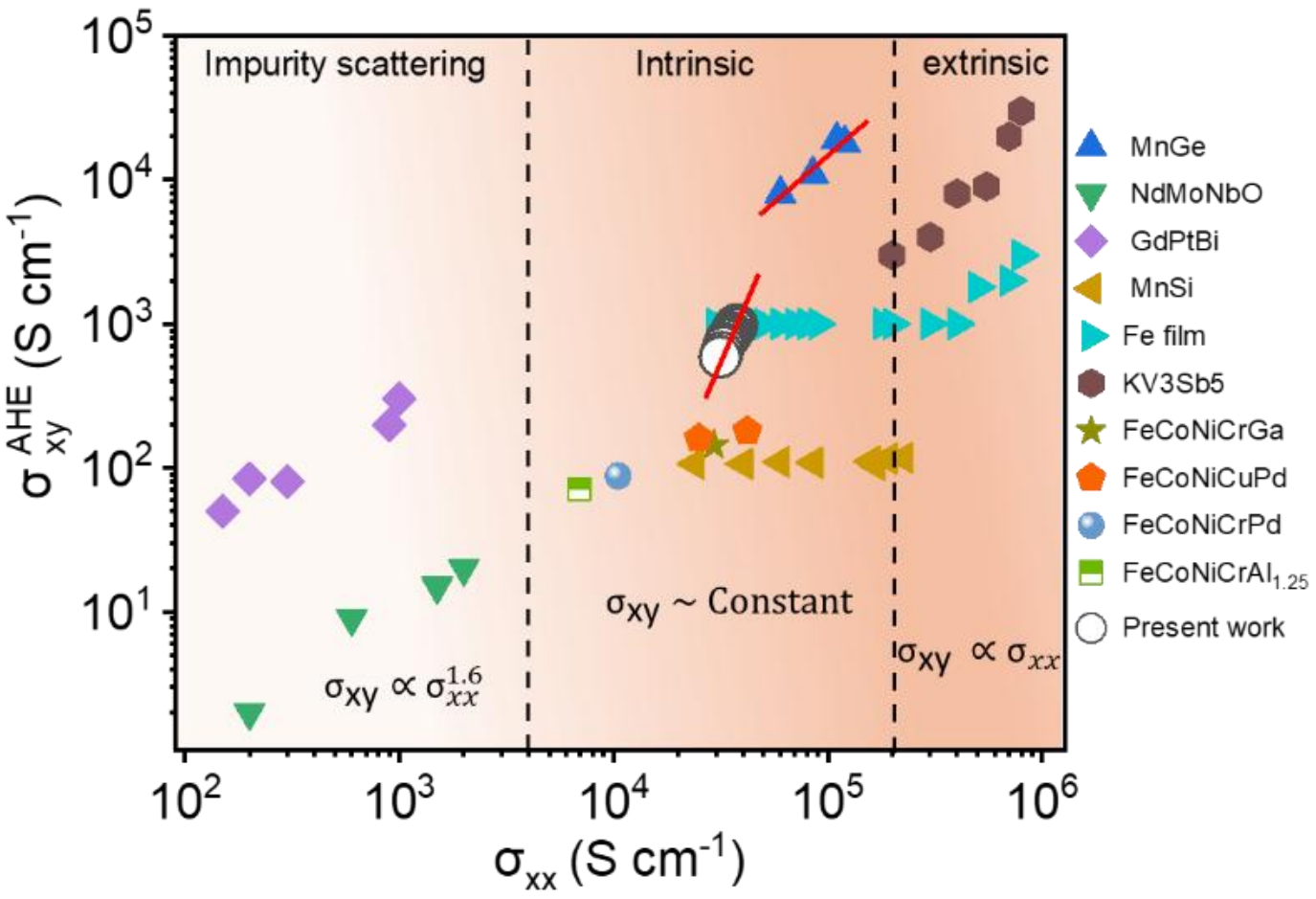

FIGURE 5: Plot for anomalous Hall conductivity ($\sigma_{xy}^{AHE}$) versus longitudinal conductivity ($\sigma_{xx}$) for various materials which distinguish three regions with different scattering mechanisms [8, 13,14, 26, 47-50]. MnGe chiral magnet and FeCoNiCrAl HEA lie in the intrinsic region with a significant skew scattering contribution.

## 2.3 Probing the antisite disorder using neutron diffraction

To probe antisite disorder, neutron diffraction measurements are performed at 300 K and 3 K (Figure 6 and Figure S4). The major diffraction reflections are associated with the BCC structure, consistent with the XRD results. However, additional weak reflections are observed and attributed to the FCC and B2 structures. The B2 structure is an ordered phase derived from the BCC phase, typically confirmed by a (100) superlattice peak at 30° in this HEA [51-52]. These additional reflections are absent in X-ray diffraction measurements due to limitations in the technique. The neutron diffraction patterns of the FeCoNiCrAl HEA are refined using

Rietveld refinement with FullProf, considering a multiphase model consisting of BCC ($Im\bar{3}m$, No. 229), B2 phase ($Pm\bar{3}m$, No. 221), and FCC ($Fm\bar{3}m$, No. 225). The inclusion of multiple phases provides a reasonable description of the experimental diffraction profile at 300 K, as shown in Figure 6a.

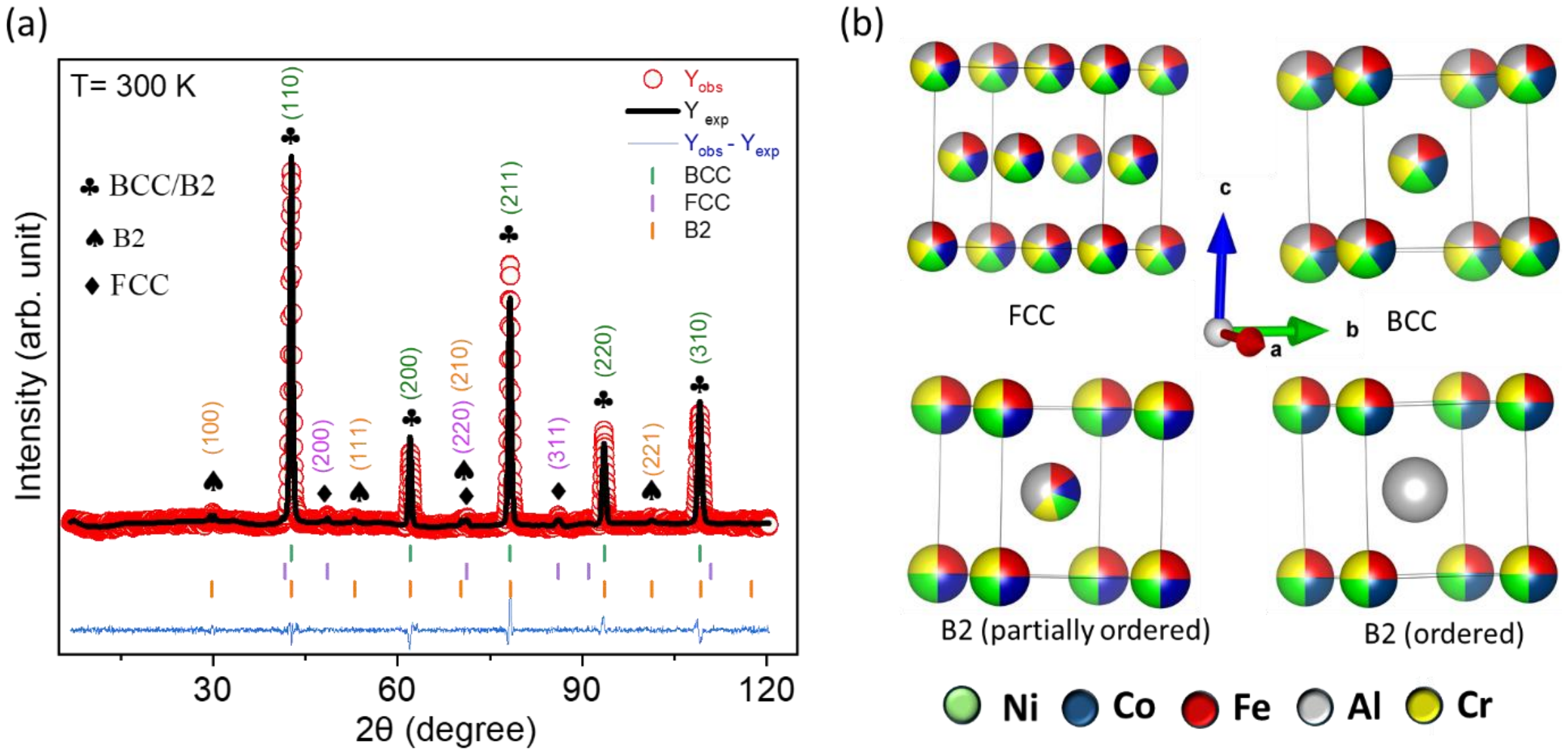

FIGURE 6: (a) Neutron diffraction pattern along with the Rietveld refinement at room temperature of annealed FeCoNiCrAl based on a multiphase model including dominant BCC, a small fraction of FCC, and B2 structures. (b) Unit cells of disordered FCC and BCC, partially ordered and fully ordered B2 structures.

The refined lattice parameters are 2.872(1) Å, 2.877(0) Å, and 3.593(6) Å for the BCC, B2, and FCC phases, respectively. The volume phase fractions are 77% for BCC, 19% for B2, and 4% for FCC. The relatively large volume fraction of the B2 phase arises from the fundamental peaks of the B2 and BCC phases being identical. Note that the superlattice (100) peak remains absent in the BCC structure. Interestingly, the occupancy derived from the neutron diffraction of the five elements in the BCC and FCC structures remains equal, whereas the occupation of the B2 structure varies drastically. BCC and FCC are the disordered phases in HEA, and refinements give an equal probability of all the elements at respective Wyckoff positions (Figure 6b). Thus, antisite disorder is not well defined here and remains absent. Such a combination of BCC and FCC structures has been observed in the CoCrFeNiGa HEA, where the resistivity exhibits typical metallic behavior without any quantum corrections [6]. In contrast, a perfectly ordered B2 structure in HEA consists of two sublattices, with Al occupying the center of one and transition metals (Co, Fe, Ni, Cr) occupying equally at the corners of the other sublattice [51-53]. However, in the present case, refinements give nearly equal occupancy of Co, Ni, Fe, and Cr at the (0, 0, 0) position, whereas they give nearly 40% occupancy of Al and 15% occupancy each of Co, Ni, Fe, and Cr at (0.5, 0.5, 0.5). These results clearly demonstrate that the B2 structure in the present study is partially ordered and gives rise to antisite disorder. Although XRD analysis shows a single-phase BCC structure, neutron diffraction clearly demonstrates the presence of a partially ordered B2 structure. The coexistence of a small fraction of the B2 structure alongside the BCC/FCC structure has been reported previously by Santodonato et al. in FeCoNiCrAl alloys with different Al concentrations [51, 52]. This study is the first to demonstrate the influence of antisite disorders on longitudinal resistivity, resulting in large AHC driven by skew scattering.

## 3. Conclusion

We have successfully synthesized BCC phase dominated FeCoNiCrAl HEA using arc melt technique followed by annealing. This HEA yielded a ferromagnetic ground state with a Curie temperature of ~ 350 K. A detailed analysis of the temperature dependence of longitudinal resistivity reveals that the competition between the EEI quantum correction and electron-phonon and electron-magnon scattering leads to minima in resistivity. The existence of such minima demonstrates antisite disorder in the FeCoNiCrAl HEA. Furthermore, the large negative magnetoresistance supports the presence of spin-disorder. This antisite disorder is also reflected in the AHE, where large AHC and AHA have been observed, driven by the skew scattering mechanism. Such a large AHC in the intrinsic conductivity scaling region provides new insight into the mechanism of skew scattering. The antisite disorder originates from the partial B2 ordering as probed by neutron diffraction measurements. The enhanced AHE response at room temperature makes the FeCoNiCrAl HEA a potential material for spintronic and Hall-sensing technologies.

## 4. Experimental Section

### Sample synthesis

Equiatomic HEA ingots with a nominal composition of FeCoNiCrAl were synthesized by vacuum arc melting under a high-purity argon atmosphere. Elemental Fe, Co, Cr, Al, and Ni powders with a purity of 99.9% (Sigma-Aldrich) were used as starting materials. To ensure a homogeneous distribution of the constituent elements, the powders were thoroughly mixed using a mortar and pestle and subsequently compacted into pellets. The pellets were then melted in an arc-melting furnace and remelted five times, with intermediate flipping after each melting cycle, to achieve chemical homogeneity throughout the alloy. A tantalum getter was employed during the melting process to minimize contamination, improve chemical reactivity, and enhance stability at elevated temperatures. For further characterization, the as-prepared alloy buttons were sectioned into appropriate dimensions. The samples were subsequently sealed in evacuated quartz tubes and annealed at 900 °C for 24 h, followed by rapid quenching in ice water to preserve the high-temperature microstructure. For clarity, the as-cast sample (before annealing) is hereafter referred to as as-prepared FeCoNiCrAl, whereas the sample annealed at 900 °C is referred to as annealed FeCoNiCrAl throughout this study.

## Characterization

### Powder X-ray Diffraction

The crystal structure was investigated using powder X-ray diffraction (XRD) measurements performed on a Rigaku TTRAX-III diffractometer (40 kV and 125mA) equipped with Bragg–Brentano geometry and Cu-Kα radiation ($\lambda$ = 1.5406 Å). The measurements were carried out over the $2\theta$ range of 30°-90°. The phase composition and structural parameters were quantitatively analyzed through Rietveld refinement of the diffraction patterns using the FullProf Suite [54].

### Neutron Diffraction

Neutron diffraction study was performed using the neutron diffractometer PD-3 at Dhruva reactor, with a neutron beam of wavelength 1.48 Å [55]. The sample was placed in a vanadium can and was exposed to the neutron beam under ambient conditions. For low-temperature neutron diffraction studies, the sample in a vanadium can was loaded into the closed-cycle refrigerator (CCR) based cryostat (M/s. A. S. Scientific, UK). The neutron diffraction data were collected at 300 K and 3 K. Refinement of neutron diffraction was performed using the FULLPROF suite [54]. Appropriate care was taken to avoid refining highly correlated parameters simultaneously.

### Rietveld refinement using the FULLPROF suite

The Rietveld refinement of the powder X-ray diffraction (XRD) data was performed considering a single-phase BCC structure (space group $Im\bar{3}m$, No. 229). In contrast, the neutron diffraction data was refined using a multiphase model comprising BCC ($Im\bar{3}m$, No. 229), B2 ($Pm\bar{3}m$, No. 221), and FCC ($Fm\bar{3}m$, No. 225) phases to account for the contributions from different crystallographic phases. Initially, the background and scale factors were refined, followed by sequential refinement of the structural and profile parameters, including peak-shape functions, peak-width parameters, and site occupancies. The quality of the refinement was evaluated using the goodness-of-fit parameter ($\chi^2$) and reliability factors, including the crystallographic factor ($R_f$), and Bragg factor ($R_B$). The refined structural parameters were considered reliable when satisfactory agreement was achieved between the experimental and calculated diffraction patterns. The structural refinement may require several hundred cycles to achieve convergence. During the refinement process, particular attention should be paid to the quality of the profile fit and the behaviour of the refined parameters, i.e., whether they are converging, or diverging.

## Energy dispersive X-ray spectroscopy

The elemental composition and mapping were investigated using field-emission scanning electron microscopy (FESEM, ZEISS Sigma 300) equipped with an energy-dispersive X-ray spectroscopy (EDS, ZEISS Sigma) system. The measurements were performed in secondary electron (SE2) detector mode at an accelerating voltage of 20 kV.

## Magnetic measurement

The temperature- and field-dependent magnetization properties were measured using a Physical Property Measurement System (PPMS, Quantum Design DynaCool 9 T) equipped with a VSM module in the temperature range 5-400 K. The temperature-dependent magnetization measurements were performed following zero-field-cooled (ZFC) and field-cooled (FC) protocols under an applied magnetic field of 100 Oe. For the ZFC measurements, the samples were initially cooled from 400 to 5 K in the absence of an applied magnetic field. Subsequently, a magnetic field of 100 Oe was applied, and the magnetization was recorded while warming the samples from 5 to 400 K. For the FC measurements, the samples were cooled from 400 to 5 K under an applied magnetic field of 100 Oe, followed by recording the magnetization during subsequent warming from 5 to 400 K under the same applied field.

## Magneto-transport measurement

The magneto-transport measurements were performed using a Physical Property Measurement System (PPMS, Quantum Design DynaCool 9 T) with a resistivity module over a temperature range of 5-300 K. A rectangular sample with dimensions of $(4 \times 2)$ $mm^2$ and a thickness of 0.37 mm was used for magneto-transport measurements. The longitudinal resistivity was measured using the conventional four-probe method. The temperature-dependent resistivity was measured by initially cooling the sample from room temperature to 5 K in the absence of an external magnetic field. Subsequently, the resistivity was recorded during warming from 5 to 300 K. The same measurement protocol was followed under an applied magnetic field of 90 kOe. The magnetoresistance has been measured in the same geometry with the applied field range ± 90 kOe at 5 K and 150 K.

In Hall measurements, electrical current (I) was applied along the x-direction, while the external magnetic field (H) was applied along the z-direction, and the transverse Hall voltage was measured along the y-direction. To eliminate the contribution of longitudinal resistivity arising from possible voltage-probe misalignment, the Hall resistivity ($\rho_{xy}$) was determined by antisymmetrizing the transverse resistivity measured under positive and negative magnetic fields, with the following relationship

$$\rho_{xy}(+H) = \frac{\rho_{xy}(I) - \rho_{xy}(III)}{2}$$

$$\rho_{xy}(-H) = \frac{\rho_{xy}(II) - \rho_{xy}(IV)}{2}$$

Here, $\rho_{xy}(I) =$ 90 kOe to 0, $\rho_{xy}(II) =$ 0 to - 90 kOe, $\rho_{xy}(III) =$ -90 kOe to 0, and $\rho_{xy}(IV) =$ 0 to 90 kOe.

## Author contributions

B.K.H. conceived the project. M.K.M. prepared the HEAs and characterized all the samples. A.S. performed the magnetic and magneto-transport measurements. S.D.K performed the neutron diffraction measurements. M.K.M. analyzed the XRD with the help of P.P. and neutron diffraction data with the help of V.S.. P.A. reviewed the manuscript. All authors discussed the results. M.K.M., and B.K.H. wrote the manuscript, with substantial contributions from all authors.

## Data availability

All data supporting the findings of this study are available within the paper and its Supplementary Material.

## Conflicts of Interest

The authors declare no conflicts of interest.

## Acknowledgements

This research was supported by the Anusandhan National Research Foundation (ANRF) through the Early Career Research Grant (ECRG) (ANRF/ECRG/2024/001328/PMS), the DST INSPIRE Faculty Fellowship (DST/INSPIRE/04/2022/003287), Government of India, and the Max Planck Society for funding under the Max Planck-India partner group project. Murli Kumar Manglam gratefully acknowledges IIT Guwahati for the Institute Post-Doctoral fellowship. The authors acknowledge the Central Instrument Facility for providing the experimental facilities and the Department of Physics, IIT Guwahati, for access to instrumentation procured through the DST project (SR/FST/PSII-037/2016).